%% file: main.tex
\documentclass[pdflatex, sn-mathphys-num]{sn-jnl}

\usepackage{multirow}
\usepackage[nolist]{acronym}
\usepackage{ifdraft}
\setkeys{Gin}{draft=false}

\usepackage{tcolorbox}

\newcommand{\todoitem}[4]{%
\ifdraft{
      \begin{tcolorbox}[title = \textbf{TODO}, colback=yellow!50!white, colframe=orange]
          \textcolor{red}{\textbf{#1} will #2 by \textbf{#3}}
          $\rightarrow$
          #4
      \end{tcolorbox}
     }{}%
}

\usepackage{float}
\usepackage{subcaption}
\usepackage{amsmath,amsfonts,bbm}
\usepackage{convide-math}
\newcommand\code[1]{\texttt{\hyphenchar\font=45\relax #1}}
\newtheorem{proposition}{Proposition}

\usepackage{tabularx}

\usepackage[algo2e]{algorithm2e}

\usepackage{pifont}
\newcommand{\yes}{\checkmark}
\newcommand{\no}{\ding{55}}

\title{
    A Framework for Transactional Processing of Edits in Multi-Model Environments with Consistency
}

\author[1]{Benedikt Jutz}
\author[2]{Zenon Zacouris}
\author[1]{Nathan Hagel}
\author[1]{Thomas Weber}
\author[1]{Thomas Alexander Voelk}
\author[1]{Konstantin Nowak}
\author[1]{Erik Burger}
\author[1]{Tobias Düser}
\author[2]{Maribel Acosta}
\author[1]{Ralf Reussner}

\affil[1]{Karlsruhe Institute of Technology, Germany}
\affil[2]{Technical University of Munich, Germany}

\keywords{
    model management,
    concurrent editing,
    consistency preservation,
    two-phase locking
}

\usepackage{hyperref}
\begin{document}

\input{0-abstract.tex}
\maketitle

\input{a-abbreviations.tex}
\input{1-introduction}
\input{2-background}
\input{3-concepts}
\input{4-locking}
\input{5-implementation}
\input{6-evaluation}
\input{7-conclusion}
\input{8-llm-disclosure}

\bibliography{bibliography}

\section*{Acknowledgements}
This paper is funded by the Deutsche Forschungsgemeinschaft (DFG, German Research Foundation) – SFB 1608 – 501798263.
The authors would like to thrank Dennis Müller for his aid in the evaluation.
This research is edited by our textician, Daniel Shea.
\input{b-authors}

\end{document}

\typeout{get arXiv to do 4 passes: Label(s) may have changed. Rerun}

%% file: 0-abstract.tex
\abstract{
    Modern cyber-physical systems are developed using multiple models that cover different aspects and have overlapping semantics.
    These overlaps give rise to complex consistency relations between models, whose fulfillment is a prerequisite for constructing the modeled systems. 
    When domain experts concurrently edit these models, conflicts between the combined user-made and consistency-preservation-induced changes must be resolved.

    In this work, we employ the concept of transactionality from databases to handle conflicts in multi-model environments with consistency preservation.
    Specifically, we adapt \ac{2PL} by defining transactions on MOF-like model structures, determining suitable lock types, and defining inverse operations to rollback any consistency-breaking transactions.
    We implement the deadlock-free variant of \ac{C2PL}, which acquires all locks beforehand, and \ac{S2PL} with deadlock handling, which supports consistency preservation as part of the transaction.
    We thus guarantee the correctness of applying edits with respect to atomicity, consistency preservation, and isolation.

    We implement variants of \ac{2PL} within a transaction manager for an existing framework for multi-model management.
    To show the feasibility of \ac{2PL}, we concurrently execute conflicting changes taken from an automotive case study, and show that they always terminate, leaving the environment in a consistent state.
}

%% file: a-abbreviations.tex
\begin{acronym}
    \acro{ASG}{Abstract Syntax Graph}
    \acro{S2PL}{Strict Two-Phase Locking}
    \acro{CPS}{Cyber-Physical System}
    \acro{MDE}{Model-Driven Engineering}
    \acro{MDSE}{Model-Driven Software Engineering}
    \acro{ACID}{Atomicity, Consistency, Isolation, Durability}
    \acro{2PL}{Two-Phase Locking}
    \acro{AL}{Altruistic Locking}
    \acro{OCL}{Object Constraint Language}
    \acro{BASE}{Basically Available, Soft State, Eventually Consistent}
    \acro{SS2PL}{Strong Two-Phase Locking}
    \acro{TO}{Timestamp Ordering}
    \acro{C2PL}{Conservative Two-Phase Locking}
    \acro{CPR}{Consistency Preservation Rule}
    \acro{VCS}{Version Control System}
    \acro{CRDT}{Conflict-Free Replicated Data Type}
    \acro{OT}{Operational Transformation}
    \acro{CAP}{Consistency, Availability, Partitioning}
    \acro{GQM}{Goal, Question, Metric}
    \acro{DSL}{Domain-Specific Language}
    \acro{EMF}{Eclipse Modeling Framework}
    \acro{SEC}{Strong Eventual Consistency}
    \acro{COW}{Copy-on Write}
    \acro{FSR}{Final-State Serializability}
    \acro{CSR}{Conflict Serializability}
    \acro{MVM}{Multi-View Modeling}
    \acro{MOF}{Meta-Object Facility}
    \acro{WFG}{Waits-For Graph}
    \acro{VSUM}[V-SUM]{Virtual Single Underlying Model}
\end{acronym}

%% file: 1-introduction.tex
\section{Introduction}
\label{sec:intro}
The development of cyber-physical systems inherently requires collaboration across different domains and domain experts.
For example, the development of modern braking systems for cars involves product managers, construction engineers, and simulation engineers \cite{hagelExplainabilityAutomatedCrossDomain2025}.
These experts work with specialized models of the system under development, i.e., for product catalogs, CAD models, and simulation models.
Yet these models share overlapping information that needs to be kept \emph{consistent} across models to build a working system.
For example, the diameter of a brake disk must be the same across all models. Especially when trying to achieve agility in the context of cyber-physical systems, consistency is a core requirement \cite{albers_2026_Steel}.
When only one developer works on the models, existing tools for multi-model management \cite{beugnard10YearsModel2024, klareEnablingConsistencyViewbased2021, ratiuReactiveLinksMultidomain2022} already propagate consistency-preserving changes to other models, relieving them of the need to maintain consistency manually.

Typically, domain experts work \emph{concurrently} on the models and make edits to them.
User edits, combined with consistency-preserving edits, may conflict because they either assign different values to features of model elements or prevent the application of each other.
In the brake system example, when the construction engineer changes the brake disk diameter in the CAD model, this change will be propagated to the simulation and product catalog models, overwriting the values for this attribute there.
If the product manager or simulation engineer \emph{also changes the diameter simultaneously}, the two changes will conflict.
Consequently, these conflicts need to be resolved. 
Within multi-model management tools, resolving conflicts arising from concurrent edits remains an open problem \cite{mittalMoMModelManagement2025}.
Existing tools either ignore conflicting edits \cite{jutzModelingMoM20252025, stunkelComprehensiveSystemsFormal2021}, or they only provide conflict and inconsistency detection \cite{hnainiOpenflexoModelManagement2025, marchezanToolCollaborativeConsistency2024}, but not their automated resolution.

In database systems, concurrent edits and conflicts are handled through the concept of \emph{transactions}~\cite{weikumTransactionalInformationSystems2002}.
Transactions group access operations on a data store, such as a relational database, under the \ac{ACID} criteria.
Transactions can be applied outside relational databases~\cite{vossenDatabaseTransactionModels1995}, for example, in industry-grade \ac{MVM} tools~\cite{PREEvisionCollaborationMultiUser}.

The main challenges in adapting transactions to consistency-preserving environments are how to define transactions themselves, and how to account for consistency preservation.
Traditionally, transactions are modeled as sequences of reads and writes to arbitrary data items \cite{bernstein1987concurrency}.
This does not account for the richer semantics of \ac{MOF}-like object structures.
Also, consistency-preserving updates need to be part of a transaction as to ensure \ac{ACID}.
Because these updates also depend on the state of the multi-model environment, they can only be determined at runtime, and require locking procedures such as \ac{S2PL} that introduce deadlocks.
Without deadlock handling, transactions will never terminate, preventing modelers from getting their work done.

With these aspects in mind, we ask the following research questions (RQs):
\textbf{
    RQ1:
    How can Two-Phase Locking be adapted to multi-model environments
    that automatically preserve consistency?
}
and
\textbf{
    RQ2:
    For realistic multi-model environments with concurrent changes, 
    does Two-Phase Locking always terminate, and preserve consistency,
    regardless of outcome?
}

For \ac{MOF}-like models, we define a suitable representation, on which we can define atomic operations, and conflicts between these operations.
We identify suitable lock types and granularities so that when locks are in conflict, so are their associated operations.
With these locks, we first implement the \ac{C2PL} locking algorithm, that avoids deadlocks at the expense of determining the entire transaction beforehand.
Then, we implement the \ac{S2PL}, where consistency preservation can be part of the transaction, and complement it with a deadlock resolution algorithm.
We provide two mechanisms for acquiring locks for consistency-preserving updates: 
one that works on the metamodel level, and another that works at the model level.
The metamodel-level mechanism derives the locks from a static analysis of the \acp{CPR}, which over-approximates which features of which metaclasses a \ac{CPR} may read and write, its \emph{footprint}.

To demonstrate the feasibility of our approach, we execute multiple change scenarios from an automotive case study which are in conflict when concurrently executed \cite{hagel_inconsistency_2026}.
In these runs, the environment modeling the case study always remains consistent, and all changes eventually finish executing.

We structure the rest of this article as follows.
We survey related work and relevant background in \autoref{sec:background}.
In \autoref{sec:concepts}, we describe transactions on multi-model environments with consistency preservation.
In \autoref{sec:locking}, we explain how \ac{2PL} can be adapted to them.
We describe details of our Vitruvius implementation in \autoref{sec:implementation}, and conduct the evaluation in \autoref{sec:evaluation}.
In \autoref{sec:conclusion}, we conclude this article.

%% file: 2-background.tex
\section{Background and Related Work}
\label{sec:background}
Our work combines multi-model environments with transactions and other concurrent editing techniques in \acf{MDE}.

\subsection{Multi-Model Environments}
\label{ssec:background:mmes}
In this work, we use the term \emph{multi-model environments} to describe modeling environments that support \ac{MVM}.
We assume that the environment is \emph{projective}, i.e., that views are generated from underlying models, and that there are \emph{multiple models} that may share overlapping information~\cite{atkinsonFundamentalRealizationStrategies2015}.
Frameworks for multi-model environments include Comprehensive Systems~\cite{stunkelComprehensiveSystemsFormal2021}, DesignSpace~\cite{ratiuReactiveLinksMultidomain2022}, OpenFlexo~\cite{beugnard10YearsModel2024}, and Vitruvius~\cite{klareEnablingConsistencyViewbased2021}.
Common to these frameworks is the problem of \emph{cross-model consistency}, that is, complex interrelations between model elements from different models.
For example, safety requirements written in temporal logic are cross-model consistency relations that need to be fulfilled~\cite{krauterBehavioralConsistencyMultimodeling2023}.
Importantly, this notion of consistency relations is more complex than other notions used in \ac{MDE}.
It encompasses metamodel conformity, as in \cite{kehrer2013consistency}, and mere value equivalence, as in \ac{BASE} semantics \cite{abadi_consistency_2012}.
A prerequisite for handling consistency problems is the ability to express different types of models and record changes to them.
For example, the Comprehensive Systems approach uses predicate logic to check consistency rules on models expressed as graph structures and expresses changes as graph transformations~\cite{stunkelComprehensiveSystemsFormal2021}.
Vitruvius strictly preserves consistency through its own \ac{DSL}, uses the \ac{EMF} as underlying modeling formalism, and defines its own change metamodel~\cite{klareEnablingConsistencyViewbased2021}.
DesignSpace requires custom adapters to record model changes, provides \emph{reactive links} to check and preserve consistency relations defined between attributes, and maintains different models within its custom \ac{MOF}-based modeling language.
Openflexo also provides assertions for consistency checks, as well as custom methods for preserving consistency, through a custom language called FML.
All mentioned frameworks do not address concurrency while automatically preserving consistency:
Vitruvius and Comprehensive Systems do not handle concurrency at all \cite{stunkelComprehensiveSystemsFormal2021, jutzModelingMoM20252025}.
In Openflexo, the detection of inconsistencies and (concurrency) conflicts is left to the users~\cite{hnainiOpenflexoModelManagement2025}.
\citeauthor{marchezanToolCollaborativeConsistency2024} have integrated a collaborative consistency checker~\cite{marchezanToolCollaborativeConsistency2024} into the collaboration infrastructure of DesignSpace~\cite{DBLP:journals/jot/HeracAMHE23}.
However, they support neither automated consistency preservation nor cross-model consistency.

\subsection{Concurrent Editing in \ac{MDE}}
\label{ssec:background:concurrentModeling}
Collaborative \ac{MDSE} is the intersection of \ac{MDSE} and collaboration techniques from classical software engineering~\cite{davidCollaborativeModelDrivenSoftware2021a}.
A major aspect is how to allow multiple modelers to work with models and edit them \emph{concurrently} while also resolving any editing conflicts.
We distinguish three approaches: model versioning, live editing, and transactions.
We describe the first two approaches here, and transactions in \autoref{ssec:background:transactions}. 

Model Versioning describes the application of \ac{VCS} principles for modeling artifacts \cite{brosch2012introduction}.
Modelers use known workflows from \ac{VCS} such as Git or Subversion (i.e., checking out models, creating branches, checking in commits, merging branches, and resolving conflicts).
The principal change here is the types of conflicts that need to be addressed.
Modern \acp{VCS} for models work with their graph representations rather than their text representations to avoid false-positive conflicts; further, \acp{VCS} consider more complex semantic conflicts between model versions.
\cite{sharbaf2023conflict} provide a comprehensive overview of how to manage conflicts in model merging.

Other approaches used in \ac{MVM} provide \emph{live editing} techniques, i.e., real-time collaboration between modellers~\cite{davidCollaborativeModelDrivenSoftware2021a}.
Modern live editing frameworks are based on \acp{CRDT}.
The idea of \acp{CRDT} is to ensure \ac{SEC}; specifically, if users (modelers) receive the same updates for an object, they will also share the same state\cite{shapiroConflictFreeReplicatedData2011b}.
Importantly, this notion of consistency is different from ensuring complex constraints within (and across) models (see \autoref{ssec:concepts:serializability}).
Examples of \acp{CRDT} in \ac{MVM} include the lowkey framework \cite{davidRealtime2023}, which guarantees only metamodel conformance rather than more complex consistency constraints.

\subsection{Concurrent Edits in Databases}
\label{ssec:background:transactions}
Transactions are logical units of processing that access shared data and are modeled as a partial order of steps.
Transactions are central to concurrent database updates, ensuring compliance with the ACID principles:
Atomicity is ensured by having the atomic unit be the transaction.
Each transaction executes either in full or not at all (i.e., \emph{commit} or \emph{abort}).
Any transaction that fails to execute is rolled back; that is, all previous operations are completely undone.
Consistency is ensured by requiring that, upon commit, every transaction maintains the consistency constraints of the database; otherwise, the transaction must abort.
Isolation is ensured when locking protocols require that each transaction executes as if it were running alone.
Durability is ensured by maintaining a log of applied operations for all transactions and using it to replay successful operations in case of a system crash.

Database systems enforce \ac{ACID} properties by schedulers that implement \emph{access protocols}.
Most schedulers are \emph{locking} schedulers, where transactions must acquire locks for each data item they want to access~\cite{vossenDatabaseTransactionModels1995}.
While this avoids conflicting operations, they may cause \emph{deadlocks}, where a set of running transactions mutually hold locks and wait for other transactions to release them.
Such deadlocks need to be detected and resolved by aborting some of the transactions involved.
A prominent family of locking protocols is \ac{2PL}, characterized by an acquisition and a release phase.
A transaction can acquire locks on data items only as long as it has not started releasing any locks.
Once it releases its first lock, it cannot acquire any more locks.

\citeauthor{steimannTransactionalEditingGiving2019} developed a \ac{S2PL} variant for single models, based on \acp{ASG} and well-formedness rules in predicate logic \cite{steimannTransactionalEditingGiving2019}.
While model and rule representations are easily extended to support multiple models, preserving consistency is out of scope for their work.
\citeauthor{debreceni2017propertyBasedLocking} implemented \emph{property-based locking} based on testing for graph patterns
\cite{debreceni2017propertyBasedLocking}.
This approach also does not consider multiple models with automated consistency preservation.

%% file: 3-concepts.tex
\section{Transactional Access Protocols}
\label{sec:concepts}
To answer \textbf{RQ1}, we develop an adaptation of locking protocols to multi-model environments with consistency preservation.
This adaptation ensures strict atomicity, consistency, and isolation.
In order to conduct the adaptation, we first need to describe the transaction model, which we do in this section.

\subsection{Running Example}
\label{ssec:concepts:brakeExample}
\begin{figure}[H]
    \centering
    \begin{subfigure}[b]{\linewidth}
        \centering
        \includegraphics[width=\linewidth]{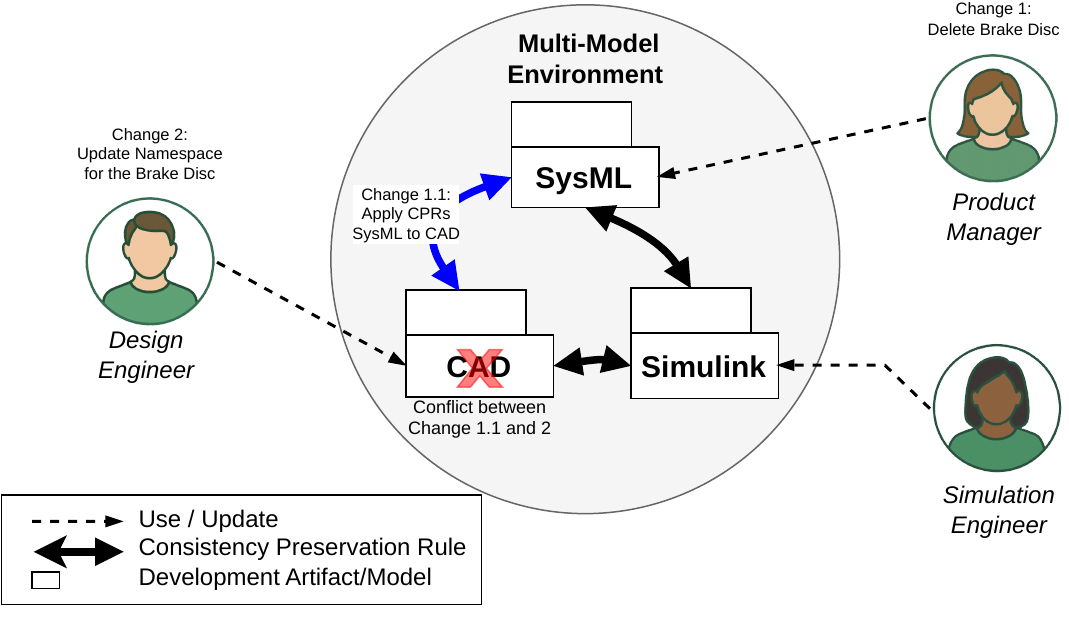}
        \caption{User- and consistency-preserving changes conflict with each other.}
        \label{fig:runningExample:prob1}
    \end{subfigure}

    \begin{subfigure}[b]{\linewidth}
        \centering
        \includegraphics[width=\linewidth]{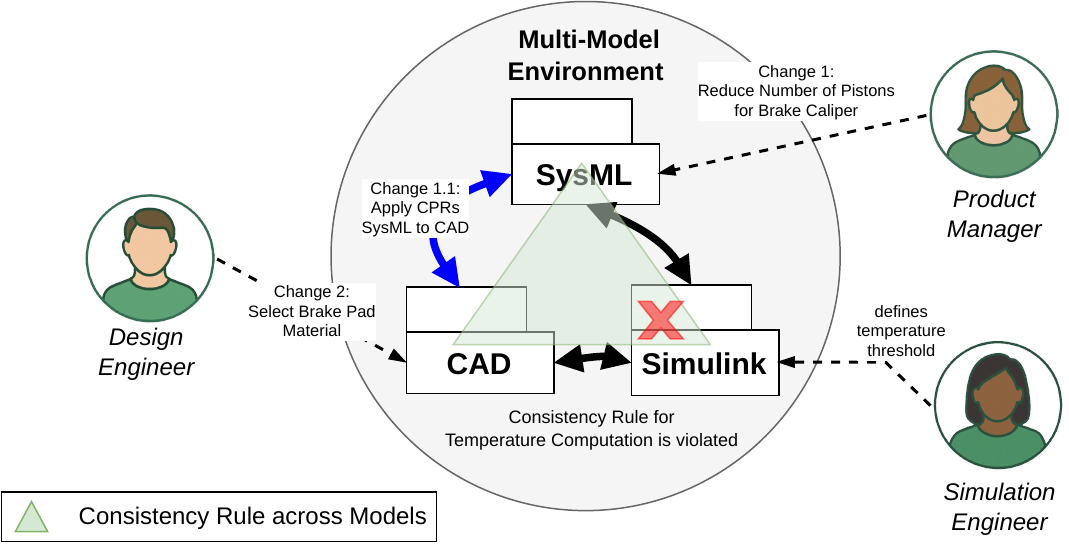}
        \caption{Concurrent application of non-conflicting changes causes an inconsistency.}
        \label{fig:runningExample:prob2}
    \end{subfigure}
    
    \caption{Brake System Running Example based on \cite{hagelExplainabilityAutomatedCrossDomain2025}, highlighting consistency problems through concurrent edits.}
    \label{fig:runningExample}
\end{figure}

The development of an automotive brake system involves various stakeholders, such as construction engineers, product managers, and simulation engineers.
Each stakeholder works on a different model: 
The product manager uses a product specification model; the construction engineer uses a 3D CAD tool; the simulation engineer uses a simulation model, e.g., Simulink. 
These models contain redundant information about the system under development, which is kept consistent by automated consistency-preservation methods.
For example, for each brake component in the product specification, there is exactly one namespace that serves as its representation in the CAD model.
Automated consistency preservation creates namespaces for each new brake component and deletes them when their corresponding component is deleted.

Assume now that the product manager deletes a brake disc, believing it to be unusable.
Consequently, consistency preservation rules will delete the namespace and its parameters.
At the same time, the construction engineer improves the brake disc by increasing its thickness parameter.
When both changes are applied simultaneously, they will be \emph{in conflict}, and only one of them can be applied, whereas the other must be undone.

Other information can only be computed from different models, without the need to explicitly store it.
For example, the surface temperature $\mathit{temp}$ of a brake disc may depend on the number of brake caliper pistons, which can be found in the product specification, but also on the surface area and brake pad material, which is stored in geometric shapes in the CAD model.
One consistency rule could now be that $\mathit{temp}$ does not exceed the temperature threshold $\mathit{temp}_{max}$ set by the simulation engineer.
Now assume that the product manager and the construction engineer coordinate their change to the brake.
The construction engineer chooses a different, less heat-resistant material, while the product manager reduces the number of pistons, which also downsizes the brake pads in the CAD model.
Neither change conflicts with the other, but under the previously mentioned consistency rule, $\mathit{temp}$ now exceeds $\mathit{temp}_{max}$, causing an inconsistency.
Such a problem is shown in \autoref{fig:runningExample:prob2}.

As we propose, both scenarios can be resolved through transactional editing.
While editing the model and applying consistency preservation, each change first acquires the relevant locks.
However, this can lead to a \emph{deadlock situation}, where two or more stakeholders hold locks for those changes that they have applied already, and now mutually wait for each other to release said locks.
This problem is further described in \autoref{sec:locking:s2pl}.

\subsection{Formal Foundations for Transactions}
\label{ssec:concepts:transactionModel}
In this subsection, we sketch a transaction model~\cite{vossenDatabaseTransactionModels1995} for multi-model environments that ensures consistency.
We can use it to adapt locking protocols based on \ac{2PL}.
We see three requirements: describing arbitrary multi-model environments, editing over transactions, and checking and maintaining consistency.

\subsubsection{Describing Multi-Model Environments}
We construct multi-model environments based on a simplified description of Object Models as defined in the \ac{OCL} standard \cite{ocl}, and thus we expect them to be applicable to the multi-model environment frameworks mentioned in \autoref{ssec:background:mmes}.

A metamodel $\metamodel$ is a set of metaclasses,
where each metaclass $\metaclass = (\metaattributes, \metareferences)$ defines untyped metaattributes $a \in \metaattributes$, and typed metareferences $r = (n_r, \metaclass_r) \in \metareferences$, consisting of a name $n_r$ and a \emph{target type} $\metaclass_r$.
For example, the brake caliper with its dimensions and the contained brake disc
can be described through
$\metaclass_{\mathit{Caliper}} = (\{a_1, a_2\}, \{r_2\}) = (\{\mathit{width}, \mathit{thickness}\},  \{(\mathit{disc}, \mathit{BrakeDisc})\})$

Tuples of metamodels $\vsumm = \metamodel_1 \times \dots \times \metamodel_n$ form a \emph{multi-model environment metamodel}.
\emph{Multi-model environments} $\mme_{\vsumm}$ over  $\vsumm$ are tuples $\left\langle \elements_1, \dots, \elements_m, \attributes, \references \right\rangle$, consisting of model elements ($\elements_1, \dots, \elements_m$), attributes ($\attributes$) and references ($\references$).
Model elements themselves are sets of identifiers $\elements_\metaclass \subseteq \allelementsof_\metaclass$, over predefined possible sets of model elements $\allelementsof_{\metaclass}$, for each metaclass $\metaclass \in \cup_{1, \dots, n} \metamodel_i$,
Attributes and references are represented as families of attribute and reference functions $\attributes/\references$.
For each attribute $a \in \metaattributes_{\metaclass}$, $\attributevalue{a}: \allelementsof_\metaclass \rightarrow \values \cup \{\myundefined\}$
    returns, given a possible model element $e$, either an value $w$ from a predefined value set $\values$, or $\myundefined$, if $e$ does not exist.
    $\values$ contains a designated, predefined initial value $\initial$.
For each reference $r = (n, \metaclass_r) \in \metareferences_{\metaclass}$,
$\referencedelements{r}: \allelementsof_\metaclass \rightarrow 2^{\allelementsof_{\metaclass_r}}$
returns a set of referenced model elements of the target type, or $\myundefined$, if $e$ does not exist.
The predefined value of $\referencedelements{r}(e)$ is the empty set $\emptyset$.

\subsubsection{Describing Transactions}
\label{ssec:concepts:transactionModel:transactions}
We build transactions from atomic operations $\writeop \in \operations$.
To check that operations preserve the structural correctness of multi-model environments, we define an \emph{applicability predicate} 
$\applicableDef: \instances[\vsumm] \times \operations \rightarrow \{0, 1\}$.
To describe the effects of operations, we also define an \emph{application function} 
$\apply: \instances[\vsumm] \times \operations \rightarrow \instances[\vsumm]$, which changes its input environment $\mme$ according to $\writeop$.

\emph{Transactions} $t = \writeop_1, \dots, \writeop_n$ are now sequences of operations from the set $\operations$ of all operations, with a set of operations $\ops{t}$, and an ordering relation $\prec_t$, but without commit or abort operations.
Multiple transactions $t_1, \dots, t_n$ form a \emph{history} $H = \writeop_1, \dots, \writeop_m$, if:
(1) all operations of each transaction occurs in $H$, i.e. $\cup_{i = 1, \dots, n} \ops{t_i} \subseteq \ops{H}$,
(2) $H$ preserves intra-transaction orderings, i.e. $\writeop_1 \prec_{t_i} \writeop_2 \implies \writeop_1 \prec_H \writeop_2$,
(3) $H$ contains either an abort or commit operation for each transaction, i.e., $\abort{i} \in H \oplus \commit{i} \in H$, and
(4) Aborts or commits to finish a transaction in $H$, i.e. 
 $\forall i = 1\dots, n, \writeop \in \ops{t_i}: \writeop \prec_H \abort{i} \lor \writeop \prec_H \commit{i}$.

We require five specific operation types for multi-model environments.
We have chosen them, along with their semantics, to always preserve structural correctness, and to construct any multi-model environment from an initially empty environment, as \cite{kehrer2013consistency} propose.

\begin{definition}{Operation Types}
    \label{def:opTypes}
    $\create{e \in \allelementsof_\metaclass}{\metaclass \in \vsumm}$
    ensures the existence of $e$ as instance of $\metaclass$.
    $\applicableDef$ is always true.
    $\apply$ adds $e$ to $\elements_\metaclass$, and sets all attribute values $\attributevalue{a}(e)$ to $\initial$, and referenced elements $\referencedelements{r}(e)$ to $\emptyset$, if $e$ was not yet in $\elements_\metaclass$.

    $\delete{e \in \allelementsof_\metaclass}{\metaclass \in \vsumm}$
    deletes $e$.
    $\applicableDef$ checks that $e$ occurs in $\elements_\metaclass$, but it has default attribute values, and no references lead to or from it.
    $\apply$ then removes $e$ from $\elements_\metaclass$, and resets all features $\attributevalue{a}/\referencedelements{r}(e)$ to $\myundefined$.

    $\set{\metaattributes_{\metaclass}}{e \in \allelementsof_\metaclass}{v_1 \in \values}{v_2 \in \values}$
    sets $\attributevalue{a}(e)$ to $v_2$. \\
    $\applicableDef$ checks that $e \in \elements_\metaclass$, and $\attributevalue{a}(e) = v_1$.

    $\add{r \in \metareferences_\metaclass}{e \in \allelementsof_\metaclass}{e_2 \in \allelementsof_{\metaclass_r}}$
    adds $e_2$ to the set $\referencedelements{r}(e)$. \\
    $\applicableDef$ checks that $e$ and $e_2$ occur in $\elements_{\metaclass}$ and $\elements_{\metaclass_r}$, respectively.

    $\remove{r \in \metareferences_\metaclass}{e\in \allelementsof_\metaclass}{e_2 \in \allelementsof_{\metaclass_r}}$
    removes $e_2$ from $\referencedelements{r}(e)$. \\
    $\applicableDef$ checks the same precondition as for $\mathit{add}$.
    $\commit{i \in \mathbb{N}}/\abort{i \in \mathbb{N}}$ are commit and abort markers for histories. 
    They are always applicable and do not modify an environment.
\end{definition}

We also define the semantics of transactions and histories in terms of those of single operations.
$\applyAllDef(\mme, \writeop_1, \dots, \writeop_n)$, the application of an operation sequence, is defined recursively as $\apply(\mme_{n - 1}, \writeop_n)$, with $\mme_{n - 1} = \applyAllDef(\mme, \writeop_1, \dots, \writeop_{n - 1})$.
$\applicableAllDef(\mme, \writeop_1, \dots, \writeop_n)$, the applicability of an entire operation sequence, is also defined as $\applicableAllDef(\mme, \writeop_1, \dots, \writeop_{n - 1}) \land \applicableDef(\mme_{n - 1}, \writeop_n)$.

\subsubsection{Handling Consistency}
Maintaining consistency for user-produced transactions requires two complementary consistency notions:
Declarative consistency, to express consistency rules to check, and operational consistency, to express consistency-preserving changes.
We base both notions on the works of \citeauthor{klare_building_2022}~\cite{klare_building_2022}.
A \emph{consistency rule} $\consistencyrule: \instances[{\vsumm}] \rightarrow \{0, 1\}$ is a predicate on all instances $\instances[\vsumm]$ of $\vsumm$.
It can be defined on both single models and across multiple models.
If $\consistencyrule(\mme) = 1$, then the environment \emph{fulfills} $\consistencyrule$, otherwise, it \emph{violates} it.
Multiple consistency rules form a \emph{specification} $\consistencyspec$.
If $\land_{\consistencyrule \in \consistencyspec} \consistencyrule(\mme)$, then $\mme$ is considered \emph{consistent}, otherwise it is considered \emph{inconsistent}.
We stress again that consistency rules can be arbitrarily complex.
In particular, they can not only express syntactic equality, but also more complex constraints, like the temperature computation formula we sketched in \autoref{ssec:concepts:brakeExample}.

For operational consistency, we reuse the notion of \emph{consistency preservation rules} introduced by \citeauthor{klare_building_2022}.
Given the consistency rule $\consistencyrule$, 
a \emph{\acl{CPR}}
$\cpr_{\consistencyrule}: \instances[\vsumm] \times \operations^{*} \rightarrow \operations^{*}$ 
produces, given an environment $\mme$ and original transaction $t \in \operations^{*}$, an consistency-preserving change $t_{\cpr} = \cpr_{\consistencyrule}(\mme, t)$.
A simple \acs{CPR} $\mathit{CPR_{createNamespaces}}(\mme, t)$, that creates a CAD namespace for a brake disc, is
\begin{equation*}
\begin{cases}
    \create{e_c}{\mathit{Namespace}}, 
    \set{name}{e_c}{\epsilon}{bdId}, \text{when} & \\
    \create{e_{bd}}{\mathit{BrakeDisc}} \in t
    \land
    \set{name}{e_{bd}}{\epsilon}{bdId} \in t; & \\
    \epsilon, \text{otherwise} &
\end{cases}
\end{equation*}
As for consistency, we assume each \ac{CPR} invocation is applicable, i.e., $\applicableAllDef(\mme, t \circ \cpr_{\consistencyrule}(\mme, t))$ holds whenever $\applicableAllDef(\mme, t)$ holds.
We further assume that applying the result of $\cpr_{\consistencyrule}$ after $t$ maintains $\consistencyrule$, i.e. $\consistencyrule(\applyAllDef(\mme, t \circ t_{cpr})) = 1$.

To preserve the consistency of $\mme$ over $\consistencyspec$, multiple \acp{CPR} may be combined, e.g., by an orchestration function, which provides an application order for \acp{CPR}.
How such an orchestration can be found is described in \cite[Chap. 7]{klare_building_2022}.
Then, an \emph{application function} 
$\cprApply_{\cprs{\consistencyspec}}: \operations^{*} \times \instances[\vsumm] \rightarrow \operations^{*}$
produces an operation sequence $t_{\cprs{\consistencyspec}} = \cprApply[\consistencyspec](\mme, t)$.
Concatenating $t_{\cprs{\consistencyspec}}$ with the original transaction $t$, produces a \emph{transaction group} $tg$, so that applying $tg$ on $\mme$ keeps it consistent.

\subsubsection{Conflict Serializability}
\label{ssec:concepts:serializability}
The correctness of locking protocols is demonstrated by their adherence to \emph{serialization classes}.
These are sets of histories that can be permuted 
to form a serial history 
where all transactions 
are executed without interleaving.
To belong to a serialization class, both the original and serial history must fulfill the same correctness criterion.
Modern locking protocols assume \ac{CSR},
which stipulates that $H$ is \emph{conflict-equivalent} to some serial history~\cite{chrysanthisCorrectnessCriteriaConcurrency1998}.
Following \citeauthor{chrysanthisCorrectnessCriteriaConcurrency1998}, two operations $\writeop_1$ and $\writeop_2$ to apply to $\mme$ are \emph{in conflict} 
if changing their application order causes them to produce different environments, or influences their applicability:
\begin{align*}
    &\conflict{\mme}{\writeop_1}{\writeop_2} \iff \\
    &\applyAllDef(\mme, \writeop_1 \writeop_2) 
    \not= 
    \applyAllDef(\mme, \writeop_2 \writeop_1) \\
    &\lor
    \applicableAllDef(\mme, \writeop_2) \not= \applicableAllDef(\apply(\mme, \writeop_1), \writeop_2) \\
    &\lor
    \applicableAllDef(\mme, \writeop_1) \not= \applicableAllDef(\apply(\mme, \writeop_2), \writeop_1) \\
\end{align*}
\emph{Conflict Serializability} of $H$ is decided by using a \emph{conflict graph} $G$, whose nodes are all transactions $t_i$, and whose edges $t_i \rightarrow t_j$ indicate 
a conflict between operations $\writeop_i \in \ops{t_i}, \writeop_j \in \ops{t_j}$,
with $\writeop_i <_H \writeop_j$.
Then, $H$ is conflict-serializable if and only if $G$ is acyclic, which can be checked in polynomial time.

By using the operation definitions we gave previously, we identify five types of conflicts.

(i) $\create{e}{\metaclass{c}}$
can conflict with
$\set{a}{e}{v_1}{v_2}$, $\add{r}{e}{e_2}$,  $\add{r}{e_2}{e}$,  $\remove{r}{e}{e_2}$,  and  $\remove{r}{e_2}{e}$, if $e \not\in \elements_{\metaclass{c}}$.
We call such a conflict a \emph{create/use} conflict: model elements must exist before their features can be modified.
    
(ii) $\delete{e}{\metaclass{c}}$
can conflict with
$\set{a}{e}{v_1}{v_2}$, $\add{r}{e}{e_2}$,  $\add{r}{e_2}{e}$,  $\remove{r}{e}{e_2}$,  and  $\remove{r}{e_2}{e}$.
We call such a conflict a \emph{delete/use}-conflict, of which there are three subtypes:
First, the $\mathit{delete}$-operation must precede any operations setting the features of $e$.
Second, in the case of $v_2 \not= \initial$, or an $\mathit{add}$-operation, such a feature-modifying operation may prevent the application of $\mathit{delete}$.
The intuition is that the $\mathit{delete}$ would cause information loss about feature values.
Third, in the case of $v_2 = \initial$, or an $\mathit{remove}$-operation, the feature-modifying operation must come before $\mathit{delete}$, to ensure all information about the state of $e$ has been removed.

(iii) $\set{a}{e}{v_1}{v_2}$ conflicts with $\set{a}{e}{v_1}{v_3}$, and $\set{a}{e}{v_2}{v_3}$.
    
(iv) $\add{r}{e}{e_2}$ and $\remove{r}{e}{e_2}$ conflict with each other.
If $\add{r}{e}{e_2}$ is applied before $\remove{r}{e}{e_2}$, then $\referencedelements{r}(e)$ does not contain $e_2$;
if $\remove{r}{e}{e_2}$ is applied instead before $\add{r}{e}{e_2}$, then $\referencedelements{r}(e)$ does contain $e_2$.

(v) $\create{e}{\metaclass{c}}$ can conflict with $\delete{e}{\metaclass{c}}$.

\subsubsection{Undo of Transactions}
\label{sec:concepts:undo}

Should transactions need to abort, either because some operation is not applicable or because they violate a consistency rule, they must be rolled back to guarantee atomicity.
Formally, this is done through the concepts of \emph{schedule expansion} and \emph{inverse operations}.
If $H$ is a history consisting of $H_1 \writeop_1 \writeop_2 H_2$, where $H_1$ and $H_2$ are some operation sequences, then $\writeop_2$ is the \emph{inverse} of $\writeop_1$, if
$\applyAllDef(\mme, H_1 \writeop_1 \writeop_2 H_2) = \applyAllDef(\mme, H_1 H_2)$.
A schedule expansion then replaces aborting with committing transactions.
Given an aborting transaction $t_a$ from $H$, the expansion $H_{expand}$ removes the $\abort{t_a}$ operation, and inserts inverse operations $\writeop^{-1}$ for each operation $\writeop \in \ops{t_a}$ instead.
These operations occur in reverse order, i.e., if $\writeop_i <_H \writeop_j$, then $\writeop_j^{-1} <_{H_{expand}} \writeop_i^{-1}$.

Some operations do not change the state of the multi-model environment and thus require a non-interfering inverse.
For example, the construction engineer explicitly links two namespaces together with $\add{links}{n_1}{n_2}$, and commits this operation as part of transaction $t_1$.
Meanwhile, the product manager connects a brake disc with a brake caliper, whose CAD namespaces are $n_1$ and $n_2$.
\acp{CPR} therefore also produce $\add{links}{n_1}{n_2}$, whose application does not change the environment.
If the product manager were to abort their transaction, issuing $\remove{links}{n_1}{n_2}$ as inverse would also undo part of $t_1$.

To prevent this, we introduce the $\noop{}$ operation with $\applicable{\mme}{\noop{}} = 1$ and $\apply(\mme, \noop{}) = \mme$.
$\noop{}$ can then be used as an inverse for operations that do not modify the state of the multi-model environment, i.e. $\apply(\mme, \writeop) = \mme$, and $\writeop \not= \noop{}$.
Regardless of whether $\noop{}$ is issued as an inverse operation or not, no additional locks need to be acquired for the undo of a transaction.

\begin{table}[h]
    \centering
    \begin{tabular}{cc}
        \toprule
        $\writeop$ & $\writeop^{-1}$ \\
        \midrule
        $\create{e}{\metaclass_c}$ & $\delete{e}{\metaclass_c}$ \\
        $\delete{e}{\metaclass_c}$ & $\create{e}{\metaclass_c}$ \\
        $\set{a}{e}{v_1}{v_2}$ & $\set{a}{e}{v_2}{v_1}$ \\
        $\add{r}{e}{e_2}$ & $\remove{r}{e}{e_2}$ \\
        $\remove{r}{e}{e_2}$ & $\add{r}{e}{e_2}$ \\
        \botrule
    \end{tabular}
    \caption{Inverse operations for each operation.}
    \label{tab:inverseOperations}
\end{table}

In case that $\writeop$ does modify $\mme$, \autoref{tab:inverseOperations} gives the correct inverse operation.

We also need to discuss the consequences of aborts on serializability.
The notion of \emph{prefix-reducibility} allows a schedule to guarantee both atomicity, and isolation at the same time~\cite{vingralek_unifying_1998}.
For a schedule to be prefix-reducible, either the permitted operations and their inverse must fulfill certain conditions with regards to commutativity, or we need to use certain variants of \ac{2PL}.
The first option is captured by \emph{normal commutativity relations}.

\begin{definition}[Normal Commutativity Relations \cite{vingralek_unifying_1998} ]
    A commutativity relation over a set of operations $\Delta$ is \emph{normal}, 
    if for two operations $\writeop, \writeop_2 \in \Delta$, the following conditions hold:
    \begin{enumerate}
        \item If $\writeop$ is in conflict with $\writeop_2$, and $\writeop^{-1}$ is not $\noop{}$, then $\writeop^{-1}$ is in conflict with $\writeop_2$.
        \item If additionally $\writeop_2^{-1}$ is not $\noop{}$, then $\writeop_2^{-1}$ is in conflict with $\writeop^{-1}$.
    \end{enumerate}
\end{definition}

In the case of multi-model environments, we cannot have normal commutativity relations.
For $\writeop_1 = \add{r}{e}{e_2}$, and $\writeop_2 = \remove{r}{e}{e_2}$, both operations may be in conflict,
yet if $e_2 \not\in \mme(\referencedelements{r}(e))$, then the inverse of $\writeop_1$ is $\remove{r}{e}{e_2}$, which commutes with $\writeop_2$.
Therefore, \citeauthor{vingralek_unifying_1998} require the use of \emph{forward-}, or \emph{backward-safe} schedulers to ensure prefix reducibility.
\emph{Strict} schedulers produce backwards-safe schedules, and therefore, we will focus on locking protocols that guarantee strictness.

%% file: 4-locking.tex
\section{Implementing Locking Protocols}
\label{sec:locking}
With the transaction model for multi-model environments defined in \autoref{sec:concepts}, we can now adapt locking protocols to these environments.

Conflict serializability can be ensured through \ac{2PL} protocols for multi-model environments.
Under such protocols, transactions must acquire suitable locks before executing operations and can only release them afterwards~\cite{bernstein1987concurrency}.
Further, transactions are divided into a \emph{growing} and \emph{shrinking} phase: 
they may only acquire locks in the growing phase, and may only release them in the shrinking phase~\cite{bernstein1987concurrency}.

Here, we discuss how the \ac{C2PL} and \ac{S2PL} locking schemes can be realized.
We first describe the required types of locks for each operation to adhere to ensure conflict serializability.
We then explain how \ac{C2PL} and \ac{S2PL} can be implemented.

\subsection{Locking Granularities and Escalation}
The correctness of \ac{2PL} hinges on the fact that the schedules it generates are conflict-serializable.
So, we need locks that prevent the inter-operation conflicts we described previously.
At the same time, we want to prevent over- and underlocking, as \citeauthor{debreceni2017propertyBasedLocking} already do.
We address this problem with \emph{multi-granularity} locking~\cite{gray_granularity_1975}.

\begin{table}
    \centering
    \begin{tabular}{c|ccccc}
        \toprule
        Lock Mode & $IS$ & $IX$ & $S$ & $SIX$ & $X$ \\ 
        \midrule
        $IS$ & \yes & \yes & \yes & \yes & \no \\
        $IX$ & \yes & \yes & \no & \no & \no \\
        $S$ & \yes & \no & \yes & \no & \no \\
        $SIX$ & \yes & \no & \no & \no & \no \\ 
        $X$ & \no & \no & \no & \no & \no \\
        \botrule
    \end{tabular}
    \caption{Lock modes and their compatibility, from~\cite{gray_granularity_1975}.}
    \label{tab:lockingModes}
\end{table}

Given the model element $e \in \elements_{\metaclass}$, we define two types of locks:
\emph{element locks} $\elemLock{e}{m}$ on the entirety of $e$, and \emph{feature locks} $\featLock{e}{f}{m}$ on its features $f \in \metaattributes_{\metaclass} \cup \metareferences_{\metaclass}$.
Here, $m$ is the \emph{lock mode}, of which we use two: \emph{intensional-exclusive} $IX$, and \emph{exclusive} $X$.
As can be seen from \autoref{tab:lockingModes}, the $IX$ and $X$ modes are not compatible to each other.
$IX$ locks can be held by multiple transactions, and allow them to hold further $IX$ or $X$ mode locks below the locked element.
Only one transaction can hold a $X$ mode lock.
Consequently, two transactions are now in conflict when they try to acquire the same lock, and one of them tries to acquire it in $X$-mode.

To prevent all conflicts between operations that we listed in \autoref{ssec:concepts:serializability}, we assign the following lock sets to operations:

\begin{itemize}
    \item $\create{e}{\metaclass{c}}$ and $\delete{e}{\metaclass{c}}$ acquire $\elemLock{e}{X}$,
    \item $\set{a}{e}{v_1}{v_2}$ acquires $\elemLock{e}{IX}$ and $\featLock{e}{a}{X}$,
    \item $\add{r}{e_1}{e_2}$ and $\remove{r}{e_1}{e_2}$ acquire $\elemLock{e_1}{IX}$, \\
    $\elemLock{e_2}{IX}$, and $\featLock{e_1}{r}{X}$.
\end{itemize}

It can then be shown that when two operations $\writeop_1$ and $\writeop_2$ are incompatible, 
$\writeop_1$ will request a lock whose lock mode makes it incompatible with another lock requested by $\writeop_2$.

\subsection{Conservative Two-Phase Locking}
\label{sec:locking:c2pl}

\begin{algorithm2e}[t]
    \KwData{Transaction Group $tg = \writeop_1, \dots, \writeop_n$,
        Multi-Model Environment $\mme$,
        and the set of Consistency Rules $\consistencyspec$.}
    \KwResult{Status: Blocked, Committed or Aborted.}
 
    \tcc{Acquire all locks beforehand}
    \For{$i \leftarrow 1$ to $n$}{
        \If{acquireLocks($tg, \writeop_i$) fails}{
            unlockFrom($tg, \writeop_j$)\;
            return Blocked\;
        }
    }
    \tcc{Execute all operations}
    $\mme' \leftarrow \mme$\;
    \For{$i \leftarrow 1$ to $n$}{
        \eIf{$\applicableDef(\mme', \writeop_i)$}{
            $\mme' \leftarrow \apply(\mme', \writeop_i)$\;
        }{
            rollback($tg, j$)\;
            return Aborted\;
        }
    }
    \tcc{Check consistency}
    \eIf{$\land_{\consistencyrule \in \consistencyspec} \consistencyrule(\mme')$}{
        unlockFrom($tg, n$)\;
        return Committed\;
    }{
        rollback($tg, n$)\;
        return Aborted\;
    }
    \caption{Conservative Two-Phase Locking.}
    \label{alg:c2pl}
\end{algorithm2e}

\autoref{alg:c2pl} shows the pseudocode of the \ac{C2PL} algorithm that we implement.
In the first phase, the algorithm attempts to acquire the relevant element- and feature-locks for each operation $\writeop_i$.
This happens with a call to the \texttt{acquire}$(t, \writeop_i)$ function.
If one locking step fails, the algorithm calls \texttt{unlock}$(t, \writeop_j)$, an unlocking step that releases the locks of $\writeop_j$ in the context of $t$.
We assume that $\texttt{acquire}$ and $\texttt{unlock}$ are atomic steps.
Any other transaction $t$ that held the conflicting locks still keeps them.
Execution of $tg$ then ends with the \texttt{Blocked} status code.

\begin{algorithm2e}
    \KwData{Transaction $t = \writeop_1, \dots, \writeop_n$ and $j$ with $1 \leq j \leq n$.}
    \For{$j \leftarrow i-1$ to $1$} {
        unlock($tg, \writeop_j$)\;
    }
    \caption{Release of all locks: unlockFrom($tg, j$).}
    \label{alg:unlock}
\end{algorithm2e}

As \citeauthor{bernstein1987concurrency} show, the lock acquisition and release step prevent deadlocks between transactions.
Deadlocks can be described through \acp{WFG}.
The nodes of such graphs are concurrently running transactions $t_i$.
Edges $t_i \rightarrow t_j$ indicate that $t_i$ is waiting for $t_j$ to release a lock, so that $t_i$ can acquire it later
An edge $t_i \rightarrow t_i$ would indicate that that $t_i$ is waiting to release a lock it already holds.
Such edges do not occur in a \ac{WFG}.
\autoref{alg:unlock} shows the unlocking loop.

In the second phase, the \ac{C2PL} algorithm applies each operation $\writeop_i$ to $\mme$.
As the previous step already acquired the locks for each $\writeop_i$, we can ensure the isolation of this step.
If one operation $\writeop_j$ should not be applicable, we need to undo all previous steps, as to ensure atomicity.
We therefore apply each inverse step $\writeop_l^{-1}$ of each previously executed operation $\writeop_l$ in reverse order.
Afterwards, we release all locks, and abort.

\begin{algorithm2e}
    \KwData{Transaction $t = \writeop_1, \dots, \writeop_n$ and $j$ with $1 \leq i \leq n$.}
    \For{$j \leftarrow i-1$ to $1$} {
        $\mme' \leftarrow \apply(\mme', \writeop_j^{-1})$\;
    }
    unlockFrom($tg, \writeop_j$)\;
    \caption{Rollback from step $j$: rollback($tg, j$).}
    \label{alg:rollback}
\end{algorithm2e}

In the third phase, the algorithm checks that all rules in $\consistencyspec$ are fulfilled, and aborts the transaction otherwise.
This step ensures the consistency of the multi-model environment.
If all rules remain fulfilled, only the locks acquired for $tg$ need to be released, and the transaction group is committed.
For the consistency check, the transaction attempting to commit acquires a global lock $G(SIX)$, that conflicts with $G(IX)$ locks.
Other transactions that do an $\apply$-step need to acquire a $G(IX)$-lock beforehand, and release it afterwards.
Only for acquiring a global lock does transaction execution wait.

Cycles $t_i \rightarrow t_j \rightarrow t_l \rightarrow \dots \rightarrow t_i$ indicate a deadlock.
Under \ac{C2PL}, if $t_i$ waits for $t_j$ to release a lock, then it does not hold locks anymore.
Consequently, no other transaction $t_k$ needs to wait on $t_i$, so the \ac{WFG} does not contain paths with more than one edge $t_i \rightarrow t_j$.
Together with the fact that there can be no self-loops $t_i \rightarrow t_i$, the \ac{WFG} is cycle-free, meaning that no deadlocks occur \cite[Sec. 3.5]{bernstein1987concurrency}.
Further, for a fixed set $T$ of transactions to execute, the \ac{WFG} always contains one transaction $t_i$ without outgoing edges, which may be executed, and removed from the \ac{WFG}.
Thus, all transactions in $T$ will eventually be executed.

One assumption of \ac{C2PL} is that the set of variables to write to is known in advance~\cite{bernstein1987concurrency}.
For multi-model environments, this means that transactions that are submitted to a \ac{C2PL} scheduler 
must be transaction groups that maintain consistency for some known state $\mme$ of the multi-model environment.
\acp{CPR} must be executed on a copy of $\mme$ before the actual transaction can start.
This copy must either be maintained by a modeller, whom we assume to a copy of the models on their client, or on the server where the transaction manager lives.
Both cases lead to unnecessary memory consumption.

\subsection{Strict Two-Phase Locking}
\label{sec:locking:s2pl}
\ac{S2PL} acts similar to the \ac{C2PL} algorithm:
It acquires locks for each operation, applies operation, handles inconsistencies through aborts, and releases its locks when committing or aborting a transaction.
The main difference is that lock acquisition must happen now for each application of a \ac{CPR} first.
Under \ac{S2PL}, the operations of a \acp{CPR} application acquire element and feature locks when they are applied, like the operations of the user.
These operations depend on the state of the multi-model environment, and therefore, can only be known at runtime.
Deriving the correct locks can be done in two ways:
First, the locks are pre-declared for each \ac{CPR}, or a standardized model modification interface is provided to which the operations defined in \autoref{def:opTypes} can be submitted to.
For sufficiently expressive \ac{CPR} languages that support reflective model access and outside code calls, directly using this interface becomes impractical.
Therefore, static analysis is required.

\paragraph{Footprints.}
A static analysis over-approximates the accesses of a \ac{CPR} on the metamodel level.
Following the footprints of model operations~\cite{jeanneretEstimatingFootprintsModel2011}, the \emph{footprint} $\footprint{\cpr} = (\readset{\cpr}, \writeset{\cpr})$ of a \ac{CPR} $\cpr$ is a read set and a write set of \emph{access items}:
a feature $(\metaclass, f)$ stands for the values of $f$ in all possible instances of $\metaclass$, 
a metaclass $\metaclass$ also for the existence of these instances,
and a metamodel $\metamodel$ for all its metaclasses.
Metaclasses cover reflective access to unknown features, while metamodels cover calls that cannot be analyzed.

A footprint is \emph{sound} if, for all $\mme$ and $t$,
(1)~the operations of $\cpr(\mme, t)$ only change values that $\writeset{\cpr}$ covers, and
(2)~$\cpr(\mme, t) = \cpr(\mme', t)$ for every environment $\mme'$ that has the same values as $\mme$ wherever $\readset{\cpr}$ covers them.
Condition~2 makes the read set the lock target: a concurrent transaction that changes no value covered by $\readset{\cpr}$ cannot change what $\cpr$ produces.

\paragraph{Type Locks.}
To acquire locks for \ac{CPR} footprints, we add \emph{type locks} on access items on the metamodel level:
\begin{enumerate}
    \item \emph{metafeature locks} $\metafeatureLock{f}{m}$ as parent of a feature lock $\featLock{e}{f}{m}$,
    \item \emph{metaclass locks} $\classLock{\metaclass}{m}$ as parent of a element lock $\elemLock{e \in \elements_\metaclass}{m}$,
    \item and \emph{metamodel locks} $\metaLock{\metamodel}$ covering all metaclass locks $\classLock{\metaclass \in \metamodel}{m}$.
\end{enumerate}

The hierarchy becomes a directed acyclic graph, which requires intention modes on all parents of a node before it is locked exclusively, and on one parent before it is locked shared~\cite{gray_granularity_1975}.
Each operation therefore also acquires $IX$ type locks above its element and feature locks.
Before a transaction applies $\cpr$ to an operation that triggers it, it acquires type locks in the shared mode $S$ (\autoref{tab:lockingModes}) on $\readset{\cpr}$.
\acp{CPR} that the operations of $\cpr$ trigger lock their own read sets before they run.
Where the elements a \ac{CPR} reads are known beforehand, e.g., the element affected by the triggering operation, element and feature locks replace type locks.

\begin{proposition}[Footprint Type Locks Cover All Conflicts]
    \label{prop:footprintLocks}
    Let $\footprint{\cpr}$ be sound, let a transaction $t_1$ hold type locks in mode $S$ on $\readset{\cpr}$ from before $\cpr$ runs until $t_1$ ends, and let all transactions hold the locks of their operations until they end.
    Then no concurrent operation changes a value covered by $\readset{\cpr}$, and every conflict between an operation of $\cpr(\mme, t)$ and a concurrent operation is a conflict between their locks.

    \begin{proof}[Proof Sketch]
        A concurrent operation that changes a value covered by $x \in \readset{\cpr}$ holds an $IX$ type lock on $x$, on an ancestor, or on a descendant of $x$, which is incompatible with $S$.
        Conflicts between operations are conflicts between their element and feature locks, as for the operations of the user.
        By condition~2, $\cpr$ thus produces the same operations as in a serial history.
    \end{proof}
\end{proposition}

\todoitem{Thomas}{The proof needs create/delete to lock the features of their metaclass: delete $e$ changes the values of all features of $e$, which a metafeature lock $\metafeatureLock{f}{S}$ in $\readset{\cpr}$ covers, but with only $\classLock{\metaclass}{IX}$ and $\elemLock{e}{X}$ the two locks do not conflict. Either restore the commented-out rule (create/delete acquire $\metafeatureLock{f}{IX}$ for all features $f$ of $\metaclass$), or make the metaclass lock the parent of its metafeature locks, so that $S$ on a metafeature requires $IS$ on the metaclass (still compatible with $IX$, so the rule is still needed).}{December 4th}{TODO}

With Proposition~\ref{prop:footprintLocks}, \ac{S2PL} produces conflict-serializable histories if all footprints are sound.
As transactions acquire locks while they run, they can deadlock.
We detect cycles in the wait-for graph and abort the youngest transaction of the cycle;
it is rolled back by applying the inverse operations of all its operations in reverse order (\autoref{sec:concepts:undo}) and resubmitted.

\paragraph{Deadlock Handling}
Unlike \ac{C2PL}, the \ac{S2PL} locking scheme may encounter deadlocks.
We handle these through maintenance of a waits-for graph, as described in \autoref{sec:locking:c2pl}.
Whenever a transaction $t_1$ blocks when trying to acquire some lock $l_1$, we look for a cycle $C = t_i \rightarrow \dots \rightarrow t_1 \rightarrow \dots \rightarrow t_i$ containing $t_1$, and abort one of the involved transactions.
Currently, we support two strategies to select this deadlock victim:
\begin{itemize}
    \item Abort $t_1$, the transaction that created the deadlock (requester dies),
    \item Abort the youngest transaction in $C$, where we associate with each $t_i$ its \emph{age} or submission order (youngest dies).
\end{itemize}
Our implementation uses the youngest-dies strategy by default.

%% file: 5-implementation.tex
\section{Implementation}
\label{sec:implementation}
We have implemented a transaction manager supporting the \ac{C2PL} locking protocol within the Vitruvius framework~\cite{klareEnablingConsistencyViewbased2021}.
We chose Vitruvius as the implementation testbed because it supports defining multi-model environments as described in \autoref{ssec:background:mmes} and is available under an open-source license.

\subsection{Transaction Management}

\begin{figure}[H]
    \centering
    \includegraphics[width=\linewidth]{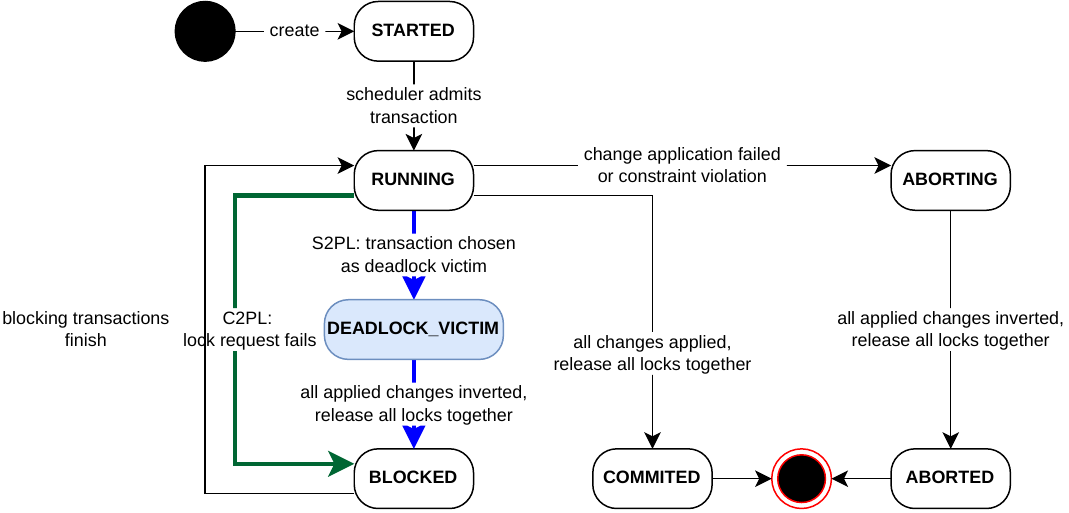}
    \caption{Transaction states in the transaction manager. 
    Blue states and transitions only occur under S12PL, green transitions only under C2PL.}
    \label{fig:stateTransitions}
\end{figure}

The transaction manager keeps \code{VitruviusChanges} within \code{TransactionState} objects, which also manage typical transaction states 
(\code{STARTED}, \code{BLOCKED}, \code{RUNNING}, \code{COMMITTED}, \code{ABORTED}).
\code{VitruviusChanges} correspond to transactions.
They consist of \code{EChanges}, which themselves correspond to the atomic operations we described in \autoref{ssec:concepts:transactionModel}.

A \code{LockManager} component manages acquisition and release of \code{ElementLocks} and \code{FeatureLocks}.
It also manages type locks, which are implemented through the \code{MetamodelLevelLock} type.
\code{LockData} objects assign \code{Locks} to the transactions that hold them, and are used to support lock sharing.
\code{TransactionLockData} objects map \code{TransactionStates} to their held \code{Locks}, and other transactions that wait for these locks to be released.
The \code{LockManager} maintains this data to detect when transactions become unblocked, and may be executed again.
Thus, when transaction $t_1$ finishes, the \code{LockManager} can detect what other transactions were waiting for $t_1$.
The schedulers use this information to restart blocked transactions.

\begin{figure}[H]
    \centering
    \includegraphics[width=0.7\linewidth]{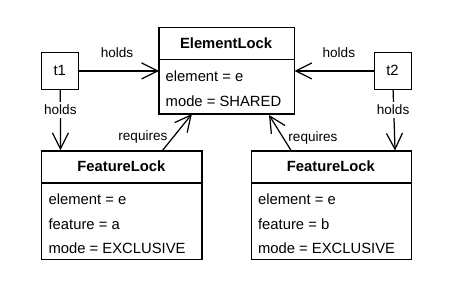}
    \caption{Use of hierarchical locks: Two transactions $t_1$ and $t_2$ may concurrently access the features $e.u$ and $e.v$, which belong to the model element $e$.}
    \label{fig:locks}
\end{figure}

\subsection{Concurrent Execution}
A \code{TransactionExecutorThread} applies a transaction according to a given protocol.
For \ac{C2PL}, a \code{C2PLThread} implements the algorithm described in \autoref{alg:c2pl}.
To ensure consistency before committing, the \code{C2PLThread} evaluates cross-model constraints written in \code{VitruvOCL}, an \ac{OCL}-dialect applicable to multiple models~\cite{oesterle_vitruviusocl_2026}.

\todoitem{Benedikt/?}{will describe S2PL and its effects on deadlocks}{November 1st}{TODO}

The \code{C2PLScheduler} takes \code{VitruviusChanges}, and constructs \code{C2PLThreads} which are then submitted to a Java ThreadPool, enabling concurrent application.
It uses the results to re-execute unblocked transactions.
\code{C2PLThreads} also handle Vitruvius-specific aspects of applying single \code{EChange}s, and their inverse changes in case of \code{ABORTS}.

When a \texttt{C2PLThread} detects it cannot acquire locks, it returns with the \code{BLOCKED} status.
Upon committing or aborting, the \code{C2PLThread} also returns the transactions that were waiting for it to terminate.
The \code{C2PLScheduler} then restarts said transactions.

\paragraph{Footprints of Reactions.}
In Vitruvius, \acp{CPR} are written in the Reactions language~\cite{kramerSpecificationLanguagesPreserving2017}, which compiles to Java.
Reactions create, delete, and modify model elements and \emph{correspondences}, i.e., links between corresponding elements of different models, identified by a tag and the metaclasses of their ends.
We compute footprints from the bytecode of the generated classes with ASM~\cite{brunetonASMCodeManipulation2002}, which includes the Java helpers that reactions call:
calls of getters of the generated \ac{EMF} interfaces map to reads of features, calls of setters and modifications of returned lists to writes, calls of factories and deletion utilities to metaclasses, calls of the correspondence API to correspondences by tag and end metaclasses, and unresolved calls to metamodels.
On the UML/Java and PCM/UML case studies, even the union of the footprints of all reactions that a change may trigger leaves about a third of all pairs of reactions conflict-free, against 20\,\% and 7\,\% for one lock per metamodel;
correspondences cause the most conflicts.

%% file: 6-evaluation.tex
\section{Evaluation}
\label{sec:evaluation}

In this section, we apply the developed transaction manager to a case study from automotive development~\cite{hagel_inconsistency_2026}.
We build the evaluation based on the automotive research platform of a brake system which enables the transfer from research results to industrial problems \cite{gesmann2025ensuring}. 
Therefore, the reported case study is not meant to represent a current industry problem but should clarify how the results are transferable to industry-motivated applications.
The described case is built on an industry-reported inconsistency situation \cite{voelk_2026_zenodo} displaying the concurrent engineering of a brake disk. 
Another domain we are using for evaluation is Formula Student race car development.
\cite{hagel_inconsistency_2026} provides a set of inconsistency scenarios derived from the real data of previous seasons and validated with domain experts.

\subsection{Models and Relationships}

Because developing a race car involves working on different parts of the car at the same time, the models operate in a multi-model environment with consistency relations between them.
In total, we use six scenarios, which use the following models corresponding to their metamodels:
The \emph{brake specification} provides the components and their properties, e.g., the thickness of a brake disc.
A \emph{CAD model} is used to model the 3D shapes of the individual components.
\emph{Simulation models} are instances of the Simulink metamodel and contain blocks and parameters that describe simulation scenarios.
For procurement, a \emph{bill of materials (BOM)} is used, which holds ordered items with their mass, material, and supplier.
Additionally, an \emph{electrical model}, a \emph{thermal model} and a \emph{test bench model} is used.

The \acp{CPR} are defined between metamodel pairs.
For attributes, for example, they derive values from the current state of a related model (e.g., computing the mass of a brake disc from its component volumes from the CAD and the densities).
At the model element level, they can create and delete elements in other models.

\subsection{Change Scenarios}
\label{sec:evaluation:caseStudy}

Six of the ten scenarios qualify as useful evaluation scenarios for this work~\cite{hagel_inconsistency_2026}.
Each scenario starts with a stakeholder editing a model.
Based on this change, \acp{CPR} react on it to propagate it through the multi-model environment.
\autoref{tab:evaluation:scenarios} provides an overview of the scenarios, grouped as pairs concerning different components of the race car.
To this, we add an industrial case reported by \citet{voelk_2026_zenodo}.

\begin{table}
    \centering
    \small
    \begin{tabularx}
        {\linewidth}
        {@{}l>{\raggedright\arraybackslash}X>{\raggedright\arraybackslash}p{0.3\linewidth}@{}}
        \toprule
        & Edit of a stakeholder & Changed by \acsp{CPR} \\
        \midrule
        R1 & Design engineer adds ventilation holes to the brake disk (CAD). & Simulation, BOM \\
        R7 & Maintenance engineer records worn pads and a thinner disk (brake specification). & Simulation \\
        \midrule
        R2 & Design engineer replaces the caliper housing by two halves (CAD). Electrical engineer changes the part number of the caliper sensor. & BOM \\
        R3 & Project manager changes supplier and material of the caliper piston (BOM). Thermodynamics engineer lowers its temperature limit. & Thermal, CAD, BOM, test bench \\
        \midrule
        R6 & Electrical engineer replaces the ABS control unit and the brake over-travel switch by one integrated unit. & Simulation, BOM \\
        R9 & Electrical engineer adds a brake over-travel sensor. & Simulation, BOM \\ \midrule
        R11 & Mechanical expert reduces the brake disk thickness. & Thermal \\
        R12 & Thermal expert adds ventilation holes to the brake disk. & Thermal \\
        \botrule
    \end{tabularx}
    \caption{Change scenarios of the case study. Each pair concerns one component of the brake system.}
    \label{tab:evaluation:scenarios}
\end{table}

\paragraph{Brake disc (R1, R7)}
Similar to the industrial case described above, one stakeholder adds holes to a brake disc, while the other changes the thickness.
The \ac{CPR} of R1 writes the disk's mass, inertia, and heat capacity into its simulation block, whereas the \ac{CPR} of R7 writes the thickness into another parameter of this block.
The operations do not conflict.

\paragraph{Brake caliper (R2, R3)}
In R2, one stakeholder modifies the CAD model.
A \acp{CPR} reads the parts of the caliper assembly to derive the total mass of the caliper item in the BOM.
In R3, a stakeholder modifies the BOM, which propagates a material change into the CAD model.

\paragraph{Brake sensors (R6, R9)}
These two scenarios both insert a new device into the same circuit.
This means, the electrical model must be updated.
\acp{CPR} add into the same Simulink block of the simulation model and add items to the BOM.
In addition, the \ac{CPR} of R9 creates its block only if another device of the circuit already has one.
R6 deletes such a device.

\paragraph{Brake disc and Thermal Analysis (R11, R12)}
Based on an industrial case reported by \citet{voelk_2026_zenodo}, we assume the following concurrent development scenario: Due to a changed requirement, the brake system must reduce its overall weight.
Two domains address this issue concurrently: The mechanical expert reduces the thickness,
while the thermal expert incorporates holes into the design, which not only reduces material but also improves ventilation at high speeds.
Both changes are valid within their own domains, but introduce difficulties in the emerging system behavior: 
Reducing the brake disk thickness reduces mass and therefore thermal capacity, negatively impacting the thermal design domain.
Introducing holes into the brake disk increases the mechanical stress and therefore the crack formation in the material
Together, these changes potentially lead to a safety-critical system failure.

\subsection{Conduction}
The Formula Student evaluation domain already has an existing Vitruvius \ac{VSUM} that contains models, \acp{CPR}, and test cases that simulate the evaluation scenarios.
We modify the this \ac{VSUM} to conduct our evaluation.
The replication package containing the \ac{VSUM} as well as the test harness and modified Vitruvius implementation is available at \url{https://zenodo.org/records/25121636}.

\begin{table}
    \centering
    \small
    \begin{tabular}{cccc}
        \toprule
        \textbf{Scenario} & \textbf{\# of Edits} & \textbf{\# of User Changes} & \textbf{\# of All Changes} \\
        \midrule
        R1 & 3 & 53 & 59 \\
        R7 & 1 & 3 & 6 \\  \midrule
        R2 & 4 & 26 & 62 \\
        R3 & 2 & 5 & 14 \\ \midrule
        R6 & 3 & 38 & 105 \\ 
        R9 & 3 & 19 & 47 \\\midrule 
        R11 & 1 & 1 & 7 \\
        R12 & 1 & 341 & 349 \\\botrule
    \end{tabular}
    \caption{Information about the change statistics for each scenario.}
    \label{tab:scenarioChanges}
\end{table}

Within each scenario, multiple changes occur at the same time, each of which we consider to be a transaction, made by one stakeholder.
For example, adding holes to a brake disc and the subsequent \acp{CPR} applications in the CAD model are one transaction, which occurs after the product manager has added ventilation in the brake specification.
Under \ac{S2PL} and \ac{C2PL}, we execute transactions within one scenario in order, but execute transactions from different scenarios in arbitrary orders.
\autoref{tab:scenarioChanges} provides further information about the changes of each scenario. 
All of them generate consistency-preserving changes, and except for R1, they make up at least half of the entire scenario.

Each scenario defines a number of assertions, that represent conditions that hold after one scenario.
For example, R1 asserts that the brake disc appears as vented both in the BOM, and the simulation model.
These assertions are a proxy to test consistency.
We count the number of violated assertions for \ac{C2PL} and \ac{S2PL}.
Further, we count how many transactions need to be aborted.

As parallel execution of multiple threads for each transactions produces non-deterministic results, we applied transactions 30 times for each scenario and locking protocol.
Also, we measure the number of aborts and violated assertions when transactions are executed in sequence:
i.e. R1 $\leftarrow$ R7, and R7 $\leftarrow$ R1.
Sequential execution helps us in identifying dependencies between the changes of two scenarios, in order to interpret the results.

For performance, we measure the time $T$ required for the transactions of each scenario to finish.
We conducted the performance measurements on a machine with an AMD Ryzen 8840HS processor and 32GB of RAM, running Linux 7.3.7 and OpenJDK 21.0.13.1.
To rule out measurement errors for the execution times, we only measured the time for the last 15 scenarios.

\subsection{Results and Findings}
Through all runs and for both locking protocols, transaction execution terminated.

\paragraph{Success Behavior of Applying Transactions}

\begin{table}
    \centering
    \small
    \begin{tabular}{cccc}
        \toprule
        \textbf{Scenarios}  & \textbf{Mode} & $\mu_{Aborts}$ & $\mu_{Violations}$ \\
        \midrule
        R1-R7  & R1$\rightarrow$R7   & 0 & 0 \\
        R1-R7  & R7$\rightarrow$R1   & 0 & 0 \\
        R1-R7  & S2PL   & 0 & 0 \\
        R1-R7  & C2PL   & 0 & 0 \\
        \midrule
        R2-R3  & R2$\rightarrow$R3   & 0 & 0 \\
        R2-R3  & R3$\rightarrow$R2   & 0 & 0 \\
        R2-R3  & S2PL   & 0 & 0 \\
        R2-R3  & C2PL   & 0 & 0 \\
        \midrule
        R6-R9  & R6$\rightarrow$R9   & 0 & 1 \\
        R6-R9  & R9$\rightarrow$R6   & 0 & 0 \\
        R6-R9  & S2PL   & 0 & 0 \\
        R6-R9  & C2PL   & 2 & 2 \\
        \midrule
        R11-R12  & R11$\rightarrow$R12   & 0 & 2 \\
        R11-R12  & R12$\rightarrow$R11   & 0 & 2 \\
        R11-R12  & S2PL  & 0 & 2 \\
        R11-R12  & C2PL  & 1 & 1 \\
        \botrule
    \end{tabular}
    \caption{Aborted Transactions and Violated Postconditions per Scenario Pair.}
    \label{tab:scenariosCorrectness}
\end{table}

Under \ac{C2PL}, the changes in scenarios R1/R7, as well as R2/23, can be applied in parallel.
The same is true under \ac{S2PL}.
However, parallel application of (R6/R9) is not possible under \ac{C2PL}.
The root cause is that a reference insertion fails for the second part of R9, after R6 has run.
R6 removes two devices from the the electrical design.
R9 tries to insert a new sensor component, but uses outdated position indices.
In Vitruvius, insertions into references use indices.
Therefore, applying R9 fails under \ac{C2PL}, but succeeds under \ac{S2PL}.
This highlights a problem with using \ac{C2PL}.
Under \ac{S2PL}, both changes for the case study succeed and modify the brake disk.
As expected, the thermal analysis fails at the end, however.

\paragraph{Performance of Locking Algorithms}
\begin{table}
    \centering
    \small
    \begin{tabular}{ccccccc}
    \toprule
        \textbf {Scenario} & \textbf{Mode} & $T_{min}$ & $T_{max}$ & $T_{med }$ & $T_\mu$ & 
        $T_\sigma$ \\ \midrule
        R1-R7 & Sequential & 54 & 69 & 59 & 59.467 & 4.155 \\
        R1-R7 & C2PL & 0 & 1 & 1 & 0.933 & 0.258 \\
        R1-R7 & S2PL & 58 & 66 & 61 & 61.667 & 2.469 \\
        \midrule
        R2-R3 & Sequential & 56 & 75 & 70 & 69.133 & 4.470 \\
        R2-R3 & C2PL & 1 & 1 & 1 & 1 & 0 \\
        R2-R3 & S2PL & 62 & 73 & 68 & 67.933 & 2.685 \\
        \midrule
        R6-R9 & Sequential & 74 & 88 & 81 & 80.867 & 3.523 \\
        R6-R9 & C2PL & 1 & 1 & 1 & 1 & 0 \\
        R6-R9 & S2PL & 65 & 72 & 66 & 67.067 & 2.120 \\
        \midrule
        R11-R12 & Sequential & 29 & 33 & 30 & 30.733 & 1.438 \\
        R11-R12 & C2PL & 3 & 4 & 3 & 3.133 & 0.352 \\
        R11-R12 & S2PL & 47 & 77 & 50 & 52 & 7.445 \\
        \botrule
    \end{tabular}
    \caption{Execution times $T$ for Transactions under different execution modes in ms, measured for the last 15 runs.}
    \label{tab:scenarioTimes}
\end{table}

\autoref{tab:scenarioTimes} shows how long it takes to execute the changes in each scenario under \ac{C2PL} and \ac{S2PL}, compared to executing them in sequence.
Under \ac{S2PL}, average execution times are comparable with sequential application, even though two transactions can be active at the same time (59 ms vs 61.67 ms for R1-R7, 69.13 ms vs 67.93 ms for R2-R3), or are even higher (30.73 ms vs 52 ms for R11 - R12).
An exception is R6-R9, where \ac{S2PL} lowers execution times (80.87 ms vs 67.07 ms).
We assume that taking locks and resolving deadlocks causes these delays.
Under \ac{C2PL}, the combined transactions of each scenario need less than 4ms in every case, and complete faster than \ac{C2PL}.
However, this does not factor in applying \acp{CPR}, as under \ac{C2PL}, we need to pre-record the consistency-preserving changes first.
Also, we encountered more aborts under \ac{C2PL}, so transactions may not have been fully executed.

%% file: 7-conclusion.tex
\section{Conclusion}
\label{sec:conclusion}

We have presented a formalization for transactions in multi-model environments
that supports the modelling of atomic operations, locks, and conflicts.
Based on this, we have developed each a Conservative and a Strict Two-Phase Locking
algorithm.
The latter supports consistency preservation as part of the transaction.
Our implementation is based on the Vitruvius framework.
We have used it to evaluate our formalization and algorithms at a case study from
automotive systems engineering.
The results show that \ac{S2PL} is able to apply consistency-preserving changes under transactional semantics, though without improved performance in terms of faster execution times.
The \ac{C2PL} meanwhile has problems with applying outdated changes and frequently aborts in for two scenarios in our case study.

In future work, we plan to evaluate the performance of our approach at larger
case studies from the cyber-physical systems domains.
The usage of \code{VitruvOCL} in its current version introduces limitations, since the complete
model has to be locked to evaluate constraints.
In a future version of the \code{VitruvOCL} interpreter, we plan to implement an impact analysis algorithm that allows us to lock only the parts of the model that are necessary to evaluate the constraint.

%% file: 8-llm-disclosure.tex
\section*{Disclosure of LLM usage}
The authors used Claude Sonnet 5.5 for implementing parts of the Transaction-Manager, and for the testing harness in the evaluation.
The authors carefully reviewed the output and take full responsibility for the results.

%% file: b-authors.tex
\section*{About the authors}

\newcommand{\authorcontact}[2]{You can contact the author at \url{#2} or visit \url{#1}.}
\newcommand{\shortbio}[2]{#1 #2}
\shortbio{Benedikt Jutz}{is a PhD researcher at KIT. 
His research interests include concurrent editing techniques for multiple models and DSLs.
\authorcontact{https://dsis.kastel.kit.edu/staff_benedikt_jutz.php}{benedikt.jutz@kit.edu}}

\shortbio{Zenon Zacouris}{is a PhD researcher at TUM, Germany.
His research interests include the simulation of transactions in multi-model systems, and the validation of knowledge graphs.
\authorcontact{www.cs.cit.tum.de/cde}{zenon.zacouris@kit.edu}
}

\shortbio{Nathan Hagel}{is a PhD researcher at KIT, Germany. His research interests include MDE, uncertainty management for cyber-physical systems, DSLs, and cloud systems.
\authorcontact{https://mcse.kastel.kit.edu/staff_nathan_hagel.php}{nathan.hagel@kit.edu}}

\shortbio{Thomas Weber}{is a PhD researcher at KIT, Germany.
His research interests include model-driven engineering and intellectual property protection.
\authorcontact{https://dsis.kastel.kit.edu/staff_thomas_weber.php}{thomas.weber@kit.edu}}

\shortbio{Thomas Alexander Voelk}{is a PhD researcher at KIT, Germany.
His research interests include engineering processes for cyber-physical systems, and engineering methods and management.
\authorcontact{https://www.ipek.kit.edu/21_12970.php}{thomas.voelk@kit.edu}}

\shortbio{Konstantin Nowak}{is a Masters student at KIT, Germany.
His field of study is Mechanical Engineering with a focus on Systems Engineering and Product Development.\authorcontact{https://www.ipek.kit.edu}{konstantin.nowak@student.kit.edu}}

\shortbio{Erik Burger}{is a Postdoctoral researcher at KIT, Germany.
His research interests include view-based development using multiple models.
\authorcontact{https://dsis.kastel.kit.edu/staff_erik_burger.php}{burger@kit.edu}}

\shortbio{Tobias Düser}{is a professor at KIT since 2023. His research interests include development and validation of cyber-physical systems of systems, and Advanced Systems Engineering.
\authorcontact{https://www.ipek.kit.edu/21_10602.php}{tobias.dueser@kit.edu}}

\shortbio{Maribel Acosta}{is a professor at TUM since 2023. 
Her research interests include knowledge graphs and database systems.
\authorcontact{www.cs.cit.tum.de/cde}{maribel.acosta@tum.de}}

\shortbio{Ralf Reussner}{is a professor at KIT since 2006. His research
interests include software architecture, predictable software quality, and view-based design methods for software-intensive
technical systems.
\authorcontact{https://dsis.kastel.kit.edu/staff_ralf_reussner.php}{reussner@kit.edu}}